\documentclass[11pt,letterpaper]{article}

\usepackage{amsmath,amssymb,amsfonts}
\usepackage{graphicx}
\usepackage[caption=false,font=footnotesize]{subfig}
\usepackage{textcomp}
\usepackage{soul}
\usepackage{comment}
\usepackage{bm}
\usepackage{physics}
\usepackage{algorithm}
\usepackage{algpseudocode}

\usepackage[margin=1in]{geometry}
\usepackage[T1]{fontenc}
\usepackage{lmodern}
\usepackage{microtype}

\usepackage{amsmath,amsfonts,amssymb}
\usepackage{amsthm}
\usepackage{mathtools}
\usepackage{physics}
\usepackage{orcidlink}
\usepackage{array}
\usepackage{multirow}
\usepackage{graphicx}
\usepackage{float}
\usepackage{textcomp}
\usepackage{url}
\usepackage{cite}
\usepackage{authblk}
\usepackage[font=normalsize]{caption}
\newenvironment{IEEEkeywords}%
{\par\medskip\noindent\textbf{Keywords: }}%
{\par}
\newcommand{\appendices}{\appendix}

\newcolumntype{C}[1]{>{\centering\arraybackslash}m{#1}}

\newtheorem{theorem}{Theorem}

\begin{document}

\title{Ideal or classical? An IQP-based test for quantum processors}

\author[1,3]{Petr Pt\'a\v{c}ek\,\orcidlink{0009-0002-4803-8350}\thanks{Corresponding author: Petr Pt\'a\v{c}ek (e-mail: petr.ptacek@vsb.cz).}}
\author[2]{Nur Kele\c{s}o\u{g}lu\,\orcidlink{0000-0002-0306-7281}}
\author[1]{Ryszard Kukulski\,\orcidlink{0000-0002-9171-1734}}
\affil[1]{IT4Innovations, VSB--Technical University of Ostrava, 17.~listopadu 2172/15, 708 33 Ostrava, Czech Republic}
\affil[2]{Institute of Theoretical and Applied Informatics, Polish Academy of Sciences, Ba{\l}tycka 5, 44-100 Gliwice, Poland}
\affil[3]{Faculty of Electrical Engineering and Computer Science, VSB--Technical University of Ostrava, 17.~listopadu 2172/15, 708 33 Ostrava, Czech Republic}

\date{\today}

\maketitle

\begin{abstract}
Quantum processors now approach 100-200 qubits, are expected to become fault-tolerant in this regime, and are
mostly accessed as cloud services. This raises a practical question for the near future: how can a classical client check that a remote device behaves like an ideal quantum processor rather than a classical adversary forging its output?
Cryptographic tests need circuits beyond early fault-tolerant devices, cross-entropy benchmarking
needs exponential classical computation, and circuits with planted secrets expose their structure publicly. We propose a test based on instantaneous quantum polynomial-time (IQP) circuits that plants no secret: all circuit angles are drawn independently from one normal distribution, and the verifier
privately draws, independently of the circuit, test subsets of size at most $\lceil\log_2 n\rceil$, where $n$ is the number of qubits. The ideal parity correlators on these subsets are computed exactly in polynomial
time, and binomial tests accept an ideal device with probability at least $1-\delta$, at a verification cost of $\Theta(\max(n^{a+1} \log n,\,n^3))$ for $N=n^a$ samples. We prove that on
subsets of size $w$ these correlators have mean $\Theta\big((we^{w\beta^2})^{-1/2}\big)$ and variance $\Theta\big((ne^{w\beta^2})^{-1}\big)$, where $\beta$ sets the spread of the angles, so all tested signals are inverse-polynomial. We benchmark the test against nine classical adversaries up to $n=128$. Simple
adversaries fail already at $N=n^2$, and the order of the strongest, maximum-entropy adversary
needed to pass grows with $a$, leading to an estimated cost of order $n^{2a}$. A heuristic analysis suggests a quadratic
gap between the costs of verification and of the best adversary found.
\end{abstract}

\begin{IEEEkeywords}
   Quantum processor verification, Instantaneous Quantum Polynomial-time (IQP) circuits, quantum advantage verification, classical spoofing, quantum benchmarking, quantum computing, cloud quantum computing.
\end{IEEEkeywords}

\section{Introduction}\label{sec:Introduction}
The field of quantum computing is transitioning rapidly from fundamental theoretical demonstrations to the deployment of physical quantum processing units (QPUs) operating with increasing numbers of qubits and declining physical error rates. Recent hardware milestones across superconducting circuits, trapped ions, and neutral-atom architectures have demonstrated processor sizes approaching and exceeding 100 to 200 qubits \cite{google2023, bluvstein2024logical, kammerlander2026compendium, cross2025modular}. This progress is further anchored by industry roadmaps as IBM's claim and execution plan toward deploying a fault-tolerant quantum computer with 200 logical qubits \cite{IBM2025QuantumRoadmap}. As physical and logical devices reach scales where classical simulation of their full quantum state space becomes computationally intractable, a critical methodological challenge emerges: how can a classical client verify that a remote quantum processor is operating as an ideal, noise-free quantum device, rather than a classical computational adversary attempting to spoof the output distribution?

This verification problem is further complicated by the cloud-based access model of modern quantum computing. Quantum processors are hosted as cloud services accessed via Application Programming Interfaces (APIs). In this API interaction paradigm, the verifier (a classical client) sends a classical description of a quantum circuit across a network to the prover (the quantum service provider or classical adversary). The prover executes the computation and returns a set of measurement outcomes (bit strings). The verifier can then apply a statistical test to these samples to decide whether to accept or reject the prover's claim of ideal quantum execution. To evaluate potential verification solutions for cloud-hosted processors, existing methodologies must be analyzed through the triad of operational resource trade-offs: the cost of the QPU sampler, the cost of the classical verifier, and the cost of the classical adversary. Heavy cryptographic schemes and period-finding algorithms (such as Shor's algorithm) guarantee polynomial verifier costs and strong adversary resistance, but demand high QPU sampler costs requiring millions of gates and fault-tolerant error correction far beyond near-term hardware \cite{brakerski2021cryptographic, shor1999polynomial, gidney2025factor}. Conversely, Cross-Entropy Benchmarking (XEB) keeps QPU costs low but suffers an exponential verifier cost $O(2^n)$ that becomes intractable beyond 50 to 70 qubits \cite{arute2019quantum, hangleiter2023computational}. The Quantum Volume benchmark faces the same obstacle, since identifying the heavy outputs of its random circuits requires classical simulation. This requirement can be removed by restricting Quantum Volume circuits to special, classically trackable subclass of quantum circuits, like parity-preserving circuits, so that the heavy outputs are known in advance and the classical cost becomes polynomial~\cite{bistron2026benchmarking}. Such tests, however, are designed primarily to quantify how well a device performs under noise, rather than to decide whether its output could have been produced by a classical simulator or adversary.

Instantaneous Quantum Polynomial-time (IQP) circuits, introduced by Shepherd and Bremner \cite{shepherd2009temporally}, offer a compelling theoretical framework for quantum advantage due to their temporal flatness, commuting diagonal $Z$ and $ZZ$ gate layers, and average-case hardness with anticoncentration properties \cite{bremner2011classical, bremner2016average, bremner2017achieving, dalzell2020how}. To lower verifier overheads, planted secret verification schemes embed a hidden mathematical structure such as a planted independent space $V$ \cite{blaser2026verifiable, bremner2023stabilizer} into the public circuit description $\boldsymbol{\theta}$, enabling the verifier to evaluate cross-entropy scores in $O(2^{cn})$ ($c > 1/2$). However, planted architectures suffer from a critical vulnerability in classical adversary security. The secret is embedded directly into the public circuit parameters, hence, sophisticated classical adversaries can execute secret-extraction attacks such as Hessian slice-rank profile analysis or canonical shrunk subspace algorithms \cite{ivanyos2021symbolic} to discover the hidden structure, thereby enabling classical adversaries to forge output samples and breaking the protocol's security guarantees \cite{kahanamoku2023forging, gross2025secret}.

These trade-offs expose a major research gap in the quantum benchmarking literature - the absence of a valid, computationally efficient, and spoofing-resistant verification benchmark engineered specifically for quantum processors in the "hundreds" of qubits regime. Despite several experimental claims since 2019, there is still no consensus on whether
quantum computational advantage has been achieved~\cite{hangleiter2026advantage}.
A central reason is verification. In random circuit sampling, the cross-entropy benchmark
used as evidence can be spoofed classically and can only be evaluated in the classically
simulable regime, so large-scale claims rest on extrapolation~\cite{hangleiter2026advantage}.

In this work, we propose an IQP verification protocol based on zero planted secrets in the public circuit, paired with private independent subset selection and we analyze the possibility of filling the presented research gap by the proposed test.
For the test proposed here, its verifier runs in time polynomial in the number of qubits and linear in the number of
samples, and its statistical guarantee is exact and non-asymptotic. Although its classical hardness is
not proven, we quantify it against nine explicit classical spoofers S1-S9 that were designed by the authors in an
iterative process assisted by large language models and find that the
strongest of them needs computation growing roughly as the square of the number of samples providing potential quadratic gap. 

In our framework, the public IQP circuit parameters $\boldsymbol{\theta}$ are sampled from i.i.d. Gaussian distributions, ensuring that $\boldsymbol{\theta}$ contains no hidden subgroup, secret subspace, or structural backdoor for a classical adversary to exploit. Instead, the verifier maintains privacy over a collection $\mathcal{S}$ of low-weight evaluation subsets ($|S| = w \le m = O(\log n)$) sampled independently of $\boldsymbol{\theta}$. Because low-weight Pauli-$Z$ parity correlators $\langle Z_S \rangle$ can be evaluated exactly in $O(2^{|S|} n |S|)$ polynomial classical time, the verifier can construct series of efficiently verifiable binomial tests on the odd counts $B_S$. 

The remainder of this manuscript is organized as follows: Section \ref{sec:iqp} defines formally the IQP circuits; Section \ref{sec:instances} formalizes the instances' parameters; Section \ref{sec:test} details the verification protocol; Section \ref{sec:experiment} reports experimental benchmarks for the introduced IQP-based test against nine classical adversary architectures; and Section \ref{sec:discuss} concludes and states future research directions.

\section{IQP circuits}
\label{sec:iqp}
Let $n$ be the number of qubits, $[n]=\{1,\dots,n\}$, and for a subset
$A\subseteq[n]$ let $Z_A=\bigotimes_{k\in A}Z_k$ denote the product of
Pauli-$Z$ operators acting on the qubits in $A$. The most widely studied case restricts
IQP circuits to Z and ZZ interactions. This IQP
circuit is specified by a real angles vector $\boldsymbol{\theta}$
and given by $C(\boldsymbol{\theta})
  = H^{\otimes n}\, D(\boldsymbol{\theta})\, H^{\otimes n}$, where 
\begin{equation}
  D(\boldsymbol{\theta})
  = \prod_{j=1}^{n} R_Z(\theta_j)
    \prod_{1\le j<k\le n} R_{ZZ}(\theta_{jk}),
  \label{eq:iqp-degree2}
\end{equation}
and $R_Z(\theta)=e^{-i\theta Z/2}, R_{ZZ}(\theta)=e^{-i\theta\, Z\otimes Z/2}$ and $\boldsymbol{\theta} = (\theta_1,\ldots,\theta_n,\theta_{1,2},\ldots,\theta_{n-1,n})$.

All correlators of the output distribution
can be effectively estimated classically and low-weight correlators can be effectively computed precisely. For $S\subseteq[n]$, the expectation value
$\langle Z_S\rangle=\bra{0^n}C^\dagger(\boldsymbol{\theta})\,Z_S\,C(\boldsymbol{\theta})\ket{0^n}$
equals the bias $\Pr[x\cdot\mathbf{1}_S=0]-\Pr[x\cdot\mathbf{1}_S=1]$ of the
parity of the output bits indexed by $S$, where $\mathbf{1}_S\in\{0,1\}^n$ is
the indicator vector of $S$. For the circuits of Eq.~\eqref{eq:iqp-degree2} (with $\theta_{kj}\equiv\theta_{jk}$),
the spins outside $S$ can be summed out explicitly, giving
\begin{equation}
  \langle Z_S\rangle
  = \frac{1}{2^{|S|}}\sum_{s\in\{\pm1\}^{S}}
    \cos\Bigl(\sum_{j\in S}\theta_j s_j\Bigr)
    \prod_{k\notin S}\cos\Bigl(\sum_{j\in S}\theta_{jk}s_j\Bigr),
  \label{eq:iqp-parity-degree2}
\end{equation}
which can be evaluated in time $O(2^{|S|}\,n\,|S|)$ and is therefore efficient
for $|S|=O(\log n)$. 

\section{IQP instances}
\label{sec:instances}

We consider IQP circuits on $n$ qubits given by vector $\boldsymbol{\theta}$.
An instance is generated by drawing all angles $\theta_j, \theta_{jk}$ independently
from a single normal distribution,
\begin{equation}
  \theta_j,\ \theta_{jk}
  \ \overset{\text{i.i.d.}}{\sim}\
  \mathcal{N}\!\left(\frac{\alpha}{\sqrt{n}},\,\frac{\beta^2}{n}\right),
  \label{eq:angles}
\end{equation}
so that an instance family is specified by three parameters: the number of
qubits $n$, the mean parameter $\alpha$, and the spread parameter $\beta$. The
$1/\sqrt{n}$ scaling keeps the variance of the total interaction angle acting
on a single qubit, $\sum_{k\neq j}\theta_{jk}$, of order one independently of
$n$. The parameter $\alpha$ introduces a common bias of all angles, while
$\beta$ controls their randomness. The instance is generated by the verifier, and only its classical description
$\boldsymbol{\theta}$ is sent to the prover. Importantly, no secret is planted
in the circuit and does not depend on the subsets that will later be used in the test.

We provide a theorem that explains the choice of the parameters for the normal distribution 
and gives the main motivation for the IQP-based test.

\begin{theorem}\label{thm:zs}
Let us consider an IQP circuit on $n$ qubits drawn according to Eq.~\eqref{eq:angles}, where $\alpha>0$ and $\beta>0$ are fixed. For any nonempty $S\subseteq[n]$ such that $|S| = w = O(\ln(n))$ we have
\begin{equation}
\begin{split}
\mathbb{E}_{\boldsymbol{\theta}}\,\langle Z_S\rangle &= \Theta\big( (we^{w\beta^2})^{-1/2} \big), \\
\mathrm{Var}_{\boldsymbol{\theta}}\,\langle Z_S\rangle &= \Theta\big( (ne^{w\beta^2})^{-1} \big)
\end{split}
\end{equation}
\end{theorem}
The proof of Theorem~\ref{thm:zs} is in Appendix~\ref{app}. By Theorem~\ref{thm:zs} we can fix $\alpha=0.75$ and $\beta=1$ as the choice for our testing instances. In that case the signal $\mathbb{E}_{\boldsymbol{\theta}}\,\langle Z_S\rangle$ decays as $\Omega(\mathrm{poly}(1/n))$ with $w=O(\log n)$, which is important to efficiently discriminate it from white noise.

\section{Test description}
\label{sec:test}

The test checks whether the empirical parities of the returned bit strings
agree with the ideal values $\langle Z_S\rangle$ on randomly chosen subsets
$S$ of small size. For the testing procedure we set $m= \lceil \log_2(n) \rceil$ and define $K_w = \lfloor n/w \rfloor$ for $w=1,\ldots,m$.

The testing procedure starts with randomly choosing $K_w$ subsets $S\subseteq[n]$ of the weight $|S|=w$ for each $w=1,\ldots,m$ that will define collections $\mathcal{S}_w$. We require that for each $w$ the chosen subsets checks parities on distinct sets of qubits, that is if $S, S' \in \mathcal{S}_w$, then $S \cap S'=\emptyset$. All collections $\mathcal{S}_w$ are kept private by the verifier and are drawn independently of the circuit. Then, the prover is requested to deliver $N$ bit strings of size $n$ that we will denote as $x^{(b)}$ for $b=1,\ldots,N$. The verifier computes for each $w=1,\ldots,m$ and each $S \in \mathcal{S}_w$ the exact parity $\langle Z_S\rangle$ from Eq.~\eqref{eq:iqp-parity-degree2} and counts the samples whose parity on $S$ is odd
\begin{equation}
  B_S=\sum_{b=1}^{N}\big(x^{(b)}\cdot\mathbf{1}_S \bmod 2\big)
  \label{eq:empirical-parity}
\end{equation}
For the ideal QPU $B_S$ follows the binomial distribution $B_S \sim\mathrm{Bin}\Big(N,\tfrac{1-\langle Z_S\rangle}{2}\Big)$, hence for each $S$ the verifier defines the two-sided $p$-value $p(B_S)$ of $B_S$ with respect to the given binomial distribution.

We set $\delta$ as the significance level of the test (we will use standard $\delta=0.05$ for experiments). Each weight $w$ is tested with the same significance level $\delta/m$ and all $S$ among $\mathcal{S}_w$ are contributing equally. Therefore, we define an upper-bound of $p$-value of the whole test as
\begin{equation}
    p = m \min_{w=1,\ldots,m} K_w \min_{S \in \mathcal{S}_w} p(B_S)
\end{equation}
and say that we reject the test if $p < \delta$.  The ideal QPU passes the test with probability at least $1- \delta$ for all instances as \begin{equation}
    \Pr[p < \delta ] \le \sum_{w, S \in \mathcal{S}_w} \Pr[ p(B_S) < \delta/(m K_w) ] \le \delta.
\end{equation}
The complete procedure is summarized in Algorithm~\ref{alg:test}.

\begin{algorithm}[t]
  \caption{IQP-based test of an ideal quantum device}
  \label{alg:test}
  \begin{algorithmic}[1]
    \Require $n,\alpha,\beta$ (instance); $N$
      (test); significance level $\delta$
    \Ensure \textsc{Accept} or \textsc{Reject}.
    \State Draw all angles $\boldsymbol{\theta}$ i.i.d.\ as in Eq.~\eqref{eq:angles}
    \For{$w=1,\dots,m$}
      \State Draw $\mathcal{S}_w=\{S_{w,1},\dots,S_{w,K_w}\}$: uniformly at random, $S_{w,a} \cap S_{w,a'} = \emptyset$, for $a\neq a'$
    \EndFor
    \State Send $\boldsymbol{\theta}$ to the prover; keep
      all $\mathcal{S}_w$ private
    \State Receive bit strings $x^{(1)},\dots,x^{(N)}\in\{0,1\}^n$
    \State Initialize $p=1$
    \For{$w=1,\dots,m$}
      \For{$a=1,\dots,K_w$}
        \State Compute $\langle Z_{S_{w,a}}\rangle$ via
          Eq.~\eqref{eq:iqp-parity-degree2}
        \State Compute $p(B_{S_{w,a}})$ via
          Eq.~\eqref{eq:empirical-parity}
          \State Set $p = \min\big(p, m K_w p(B_{S_{w,a}})\big)$
      \EndFor
    \EndFor
    \If{$p<\delta$}
        \State \Return \textsc{Reject}
      \EndIf
    \State \Return \textsc{Accept}
  \end{algorithmic}
\end{algorithm}

\section{Experiment}
\label{sec:experiment}

We benchmark the IQP-based test (Algorithm~\ref{alg:test}) against nine classical adversaries, S1--S9 that were designed with the assist of large language models (Anthropic's Claude Opus~5.5 and
Claude Fable~5.1, Claude Fable~5.2, and Google's Gemini 4~Hydrogen, and Gemini~1.5). The adversary S4 is tested with three settings $k=2,3,4$. The specific technical description of them is presented in Appendix~\ref{app:s}.

Each adversary receives the full description
$\boldsymbol\theta$ of the instance, exactly as an honest prover does, but knows nothing about the test sets
$\mathcal S_w$. They differ in which part of the exactly computable information about the instance they reproduce.
All simulations were run in Python on a personal workstation with an Intel Core i7-9750HF CPU
(2.60\,GHz, 6 cores, 12 threads). The code is available on GitHub~\cite{github_rk}.

We have two parameters of our benchmark: $n$ the number of qubits which we choose $n \in \{8,12,16,24,32,48,64,96,128\}$ and $N$ the number of bit strings required. We use a parameter $a$ to quantify the number $N= n^a$, where $a \in \{1,2,2.5,3,4\}$. 
For each pair $(n,a)$ and each spoofer S we run single instance experiment due to computational limitations. In total we have $9 [n] \times 5 [a] \times 11 [S] = 495$ possible instances to run. We run the values of $a$ in increasing order and drop a spoofer from all larger $a$ once it yields an extremely small $p$-value, since a larger $N$ only increases the power of the test. Such an elimination is a decision taken across the whole campaign rather than within a single
test, so we set its threshold with the union bound. Each run yields a valid $p$-value hence an ideal sampler would be
rejected in approximately $25$ runs. Therefore, we use
updated $\varepsilon=10^{-5}$ threshold rule for $p$-value, for which the probability the ideal sampler is reject is below $0.5\%$.

\subsection{Results}

\begin{figure*}[!t]
  \centering
  \subfloat[\label{fig:p_a1}]{\includegraphics[width=0.49\textwidth]{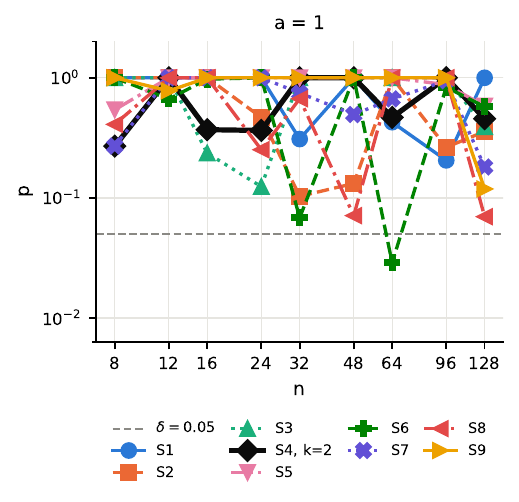}}
  \hfill
  \subfloat[\label{fig:t_a1}]{\includegraphics[width=0.49\textwidth]{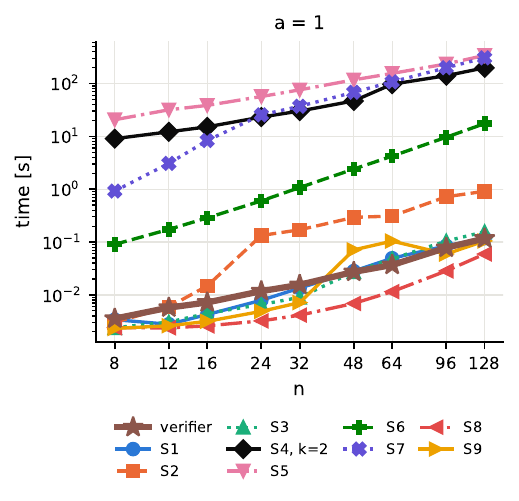}}
  \caption{Results for $a=1$ with a single instance for each $n$.
  (a)~$p$-value of the test for each adversary versus the number of qubits $n$; the test rejects
  when $p<\delta=0.05$ (dashed line). The vertical axis is logarithmic in $p$ for
  $p\ge10^{-10}$ and logarithmic in $\log_{10}p$ below; values below $10^{-100}$ are drawn on a
  dotted line. (b)~Wall-clock time of the verifier and of each adversary on the personal workstation.}
  \label{fig:results_a1}
\end{figure*}

We start the benchmark with $a=1$ (Fig.~\ref{fig:results_a1}). All classical adversaries stay
in the region $p\ge\delta$ and pass the test, with a single exception, S6 at $n=64$, which is
consistent with the expected rate $\delta$ of statistical fluctuations over the $81$ tests of
this round.

\begin{figure*}[!t]
  \centering
  \subfloat[\label{fig:p_a2}]{\includegraphics[width=0.49\textwidth]{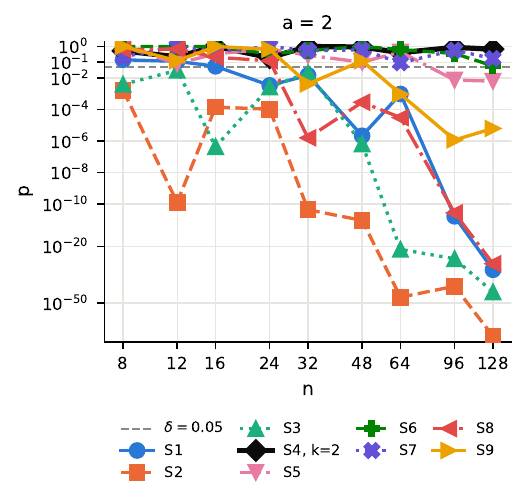}}
  \hfill
  \subfloat[\label{fig:t_a2}]{\includegraphics[width=0.49\textwidth]{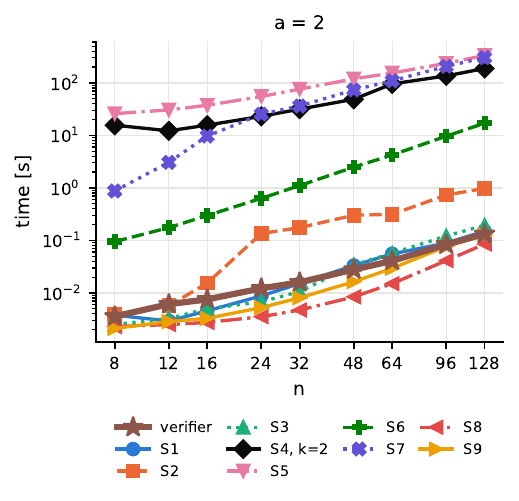}}
  \caption{Same as Fig.~\ref{fig:results_a1} for $a=2$. Adversaries eliminated at a smaller $a$
  are not shown.}
  \label{fig:results_a2}
\end{figure*}

In the next round, $a=2$ (Fig.~\ref{fig:results_a2}), the adversaries S1, S2, S3, S8 and S9 drop
below the elimination threshold $\varepsilon=10^{-5}$ and are excluded from the following rounds;
their wall-clock times are comparable to that of the verifier, within about an order of
magnitude. The adversaries S4 ($k=2$), S5, S6 and S7 stay above $\varepsilon$, although S5 falls
below $\delta$ for $n=96$ and $128$. At $n=128$ these remaining adversaries take more than two
orders of magnitude longer than the verifier.

\begin{figure*}[!t]
  \centering
  \subfloat[\label{fig:p_a2.5}]{\includegraphics[width=0.49\textwidth]{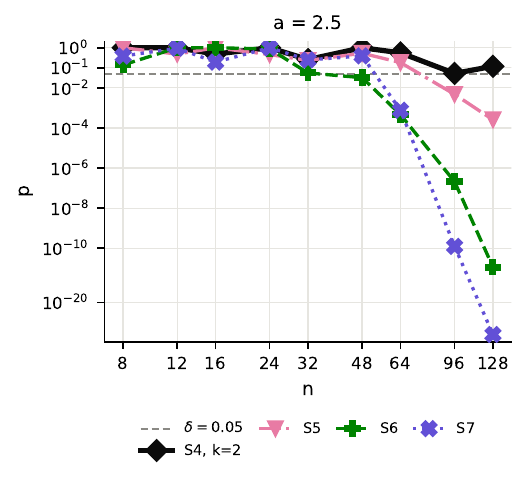}}
  \hfill
  \subfloat[\label{fig:t_a2.5}]{\includegraphics[width=0.49\textwidth]{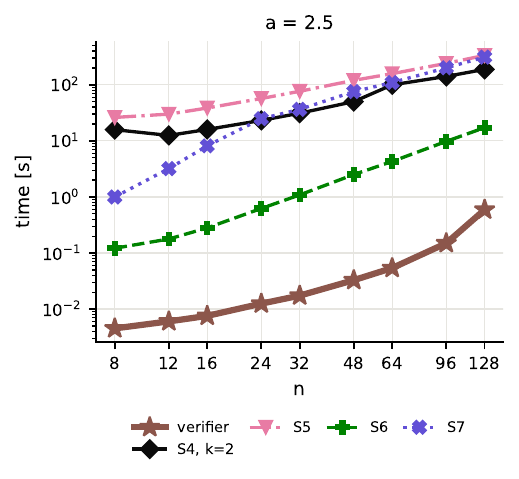}}
  \caption{Same as Fig.~\ref{fig:results_a1} for $a=2.5$. Adversaries eliminated at a smaller
  $a$ are not shown.}
  \label{fig:results_a2.5}
\end{figure*}

For $a=2.5$ (Fig.~\ref{fig:results_a2.5}), S6 and S7 drop below $\varepsilon$ at $n=96$ and
$128$ and are eliminated. S4 ($k=2$) passes the test, while S5 stays above $\varepsilon$ but
below $\delta$; at $n=128$ both take more than two orders of magnitude longer than the verifier.

\begin{figure*}[!t]
  \centering
  \subfloat[\label{fig:p_a3}]{\includegraphics[width=0.49\textwidth]{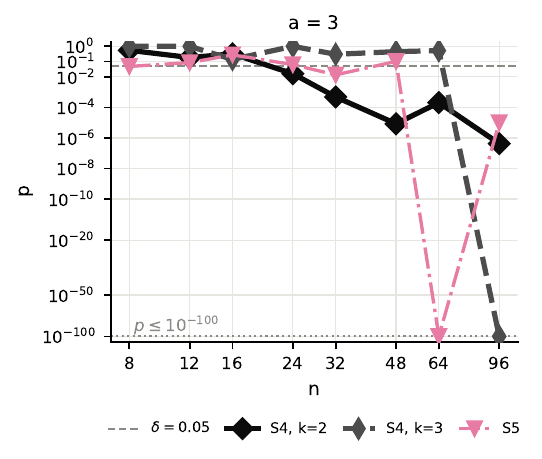}}
  \hfill
  \subfloat[\label{fig:t_a3}]{\includegraphics[width=0.49\textwidth]{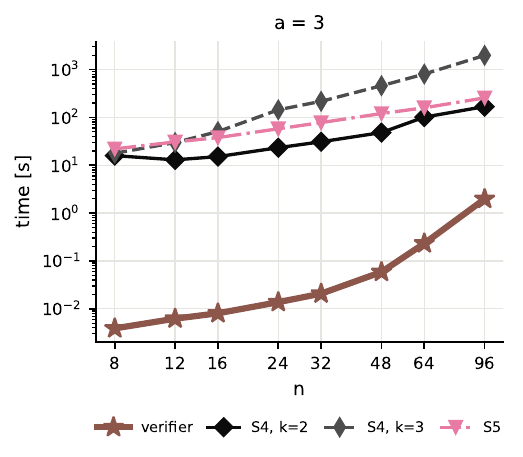}}
  \caption{Same as Fig.~\ref{fig:results_a1} for $a=3$. Adversaries eliminated at a smaller $a$
  are not shown.}
  \label{fig:results_a3}
\end{figure*}

For $a=3$ (Fig.~\ref{fig:results_a3}) we run the simulation up to $n=96$ and add the stronger
adversary S4 with $k=3$. S4 with $k=3$ keeps passing the test, whereas S4 with $k=2$ falls below
$\varepsilon$ at $n=48$ and $96$ and is eliminated; S5 stays at the border of the elimination
threshold. Two runs, S5 at $n=64$ and S4 with $k=3$ at $n=96$, return $p$-values below the
numerical range ($p<10^{-308}$) after passing comfortably at smaller $n$. We attribute these
jumps most likely to a numerical failure of the adversary's fit or sampling rather than to a
genuine model error, and report them as obtained.

\begin{figure*}[!t]
  \centering
  \subfloat[\label{fig:p_a4}]{\includegraphics[width=0.49\textwidth]{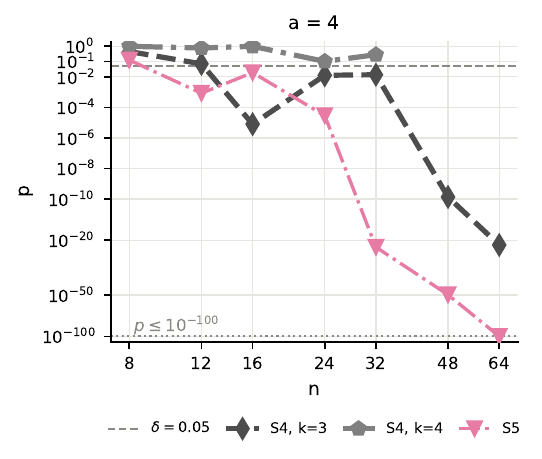}}
  \hfill
  \subfloat[\label{fig:t_a4}]{\includegraphics[width=0.49\textwidth]{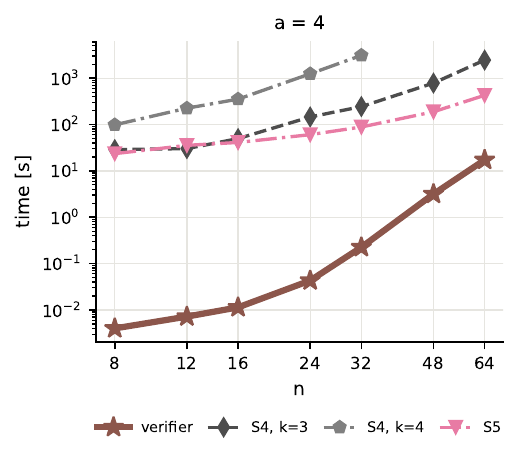}}
  \caption{Same as Fig.~\ref{fig:results_a1} for $a=4$. Adversaries eliminated at a smaller $a$
  are not shown.}
  \label{fig:results_a4}
\end{figure*}

Finally, for $a=4$ (Fig.~\ref{fig:results_a4}) we add S4 with $k=4$, run up to $n=32$. All
remaining adversaries fail except S4 with $k=4$. At $n=64$ the verification takes about $17$\,s, 
whereas S4 with $k=3$ needs about
$40$\,min, and S4 with $k=4$ needs almost an hour already at $n=32$.

Across the rounds, the smallest order $k$ for which S4 passes grows with $a$: $k=2$ up to
$a=2.5$, $k=3$ at $a=3$, and $k=4$ at $a=4$.

\section{Conclusion and discussion}\label{sec:discuss}
The results presented in Section~\ref{sec:experiment} suggest that, for a sufficiently large
sample budget $a$ and $n\ge64$, the proposed IQP instances cannot be spoofed by the tested
classical adversaries S1--S9 within the computational budget of a workstation. A second
observation is that increasing the computational power of an adversary, here the order $k$ of
S4, allows it to pass the test at larger $a$. The relevant question is therefore how fast this
power has to grow. We compare the complexity of the QPU sampler, the verifier and the adversary
S4, which we chose as the strongest candidate. The sampler needs $N=n^a$ shots. The verifier
needs $\Theta(n^3)$ operations to compute $\langle Z_S\rangle$ for all test sets and
$\Theta(n^{a+1}\ln n)$ operations to count the odd parities $B_S$, in total
$\Theta(\max(n^{a+1}\ln n,\,n^3))$. For S4 of order $k$, one Glauber sweep costs $\simeq n^k$,
and reproducing the correlators to the resolution $N^{-1/2}$ of the test requires of order $N$
samples in the fit; we therefore estimate its complexity as $\simeq n^{a+k}$.

A precise estimate of the order $k$ needed to pass the test would require a wider benchmark, but
its scaling can be estimated heuristically and compared with the experiment. Correlators up to
weight $k$ fix every contribution to $\langle Z_S\rangle$ that splits into independent clusters
of at most $k$ qubits, so the adversary reproduces these contributions exactly. Errors on a
correlator of weight $w=k+1$ therefore come only from its fully connected part. Connecting $k+1$
qubits requires at least $k$ two-qubit gates with angles of order $n^{-1/2}$, which gives an
error of order $n^{-k/2}$. With $N=n^a$ samples the sensitivity of the test is of order
$n^{-a/2}$, so hiding the error requires $n^{-k/2}\le n^{-a/2}$, i.e.\ $k\ge a$. This agrees with
the benchmark: S4 of order $k$ passes for $a\le k$ and fails at $a=k+1$ for $k=2,3$, while
S4 with $k=4$ passes at $a=4$. Since $k\ge a$ gives an adversary cost $\simeq n^{2a}=N^2$,
compared with $\Theta(Nn\ln n)$ for the verifier, this supports a plausible quadratic gap
between the verifier and the classical adversary.

For an end-to-end estimate, take $n=96$ and $a=4$. Based on the
published circuit throughput of IBM processors~\cite{ibm_nighthawk}, collecting the samples
would take about $6$ hours on a $156$-qubit Heron processor and about half an hour to an hour on
the $120$-qubit Nighthawk. On our workstation, S4 with $k=3$, which already fails the test,
would need about $7$ hours, and S4 with $k=4$ at least about two weeks, while the verification
takes minutes. This estimate concerns only the sampling time: at this circuit depth, of order
$10^4$ two-qubit gates, current devices without error correction produce outputs close to white
noise, which the test rejects.

We see natural directions for extending this study. All results above were obtained on a
personal workstation, which limits the number of instances and the sample budget. On a
supercomputer, the classical adversaries can be run on many instances for every $n$, with larger
sample budgets and larger system sizes. This would give reliable rejection rates and, more
importantly, the scaling of the adversaries' errors with $n$ in the range $100\le n\le200$.
Moreover, a natural classical competitor that we have not tested at scale is approximate
simulation with matrix product states (MPS) or, more generally, tensor networks. Because the
circuits contain all-to-all $ZZ$ interactions, there is no natural one-dimensional ordering of
the qubits, and the bond dimension required for a given accuracy is expected to grow quickly with
$n$. Distributed, GPU-accelerated tensor-network simulations on a supercomputer would determine
the largest practical bond dimension and whether the resulting samples pass the test.

\appendices
\section{Description of classical adversaries}\label{app:s}
We label the gates by their supports, $\mathcal G=\{\{j\}:j\in[n]\}\cup\{\{j,l\}:1\le j<l\le n\}$, and write
$\theta_g$ for the angle of the gate $g\in\mathcal G$. Only the gates $\mathcal G_S=\{g\in\mathcal G:|g\cap S|\text{ odd}\}$
contribute to $\langle Z_S\rangle$. Writing Eq.~\eqref{eq:iqp-parity-degree2} as an average over $z\in\{\pm1\}^n$ of
$\prod_{g\in\mathcal G_S}e^{i\theta_g\sigma_g}$, with $\sigma_g=\prod_{k\in g}z_k$, and expanding
$e^{i\theta_g\sigma_g}=\cos\theta_g+i\sigma_g\sin\theta_g$ gives
\begin{equation}
  \langle Z_S\rangle=\sum_{F}(-1)^{|F|/2}\!\!\prod_{g\in\mathcal G_S\setminus F}\!\!\cos\theta_g\prod_{g\in F}\sin\theta_g,
  \label{eq:adv-cycles}
\end{equation}
where $F\subseteq\mathcal G_S$ runs over the sets of gates that cover every qubit an even number of times (closed
cycles). The term $F=\emptyset$ is the product of cosines; all other terms, the smallest of which contain four gates,
describe interference between gates. For a bit string $x$ we write $s_j=(-1)^{x_j}$ and
$s_A=\prod_{j\in A}s_j=(-1)^{x\cdot\mathbf 1_A}$, and
\begin{equation}
  f_w(x)=\binom nw^{-1}\sum_{|S|=w}s_S,\quad
  \bar c_w=\binom nw^{-1}\sum_{|S|=w}\langle Z_S\rangle
  \label{eq:adv-averages}
\end{equation}
for the average parity of $x$ over all subsets of size $w$ and the corresponding ideal average correlator.
Note that $f_w(x)$ depends only on the Hamming weight $|x|$.

\subsection{S1: Incoherent adversary}
S1 replaces every gate $g$ by a random flip of the bits in $g$ (one bit or a pair), applied independently with
probability $\sin^2(\theta_g/2)$. A flip of $g$ changes the parity on $S$ exactly when $g\in\mathcal G_S$, and
$1-2\sin^2(\theta_g/2)=\cos\theta_g$, hence
\begin{equation}
  \langle Z_S\rangle_{\mathrm{S1}}=\prod_{g\in\mathcal G_S}\cos\theta_g .
  \label{eq:adv-s1}
\end{equation}
S1 keeps the term $F=\emptyset$ of~\eqref{eq:adv-cycles} and drops all interference. It is exact for $|S|=1$, and its
error grows with $|S|$ and with the common part $\alpha$ of the angles.

\subsection{S2: Average-correlator adversary}
S2 uses only the averages $\bar c_w$ of the tested weights $w=1,\dots,m$ and samples from the permutation-symmetric
maximum-entropy distribution
\begin{equation}
  P_{\mathrm{S2}}(x)\propto\exp\Big(\sum_{w=1}^m c_wf_w(x)\Big),
  \label{eq:adv-s2}
\end{equation}
with multipliers $c_w$ chosen such that $\mathbb E_{P_{\mathrm{S2}}}[f_w]=\bar c_w$. All subsets of the same size receive
the same value $\bar c_w$, so S2 is blind to the differences between subsets caused by the specific angles.

\subsection{S3: Symmetric adversary with flips}
S3 splits every angle into a common part and a deviation, $\theta_g=\hat\mu+(\theta_g-\hat\mu)$, where $\hat\mu$ is the
mean of all angles. The circuit with all angles equal to $\hat\mu$ is invariant under permutations of the qubits, so it
can be sampled exactly (its state is described by $n+1$ amplitudes in the Dicke basis). S3 samples this circuit and
then flips bits as S1, with probability $\sin^2\big((\theta_g-\hat\mu)/2\big)$, which gives
\begin{equation}
  \langle Z_S\rangle_{\mathrm{S3}}=E_{\mathrm{sym}}(\hat\mu,|S|)\prod_{g\in\mathcal G_S}\cos(\theta_g-\hat\mu),
  \label{eq:adv-s3}
\end{equation}
where $E_{\mathrm{sym}}(\hat\mu,w)$ is the parity of the uniform-angle circuit on any $w$ qubits. The interference
caused by the common part of the angles is reproduced exactly, while their disorder is treated incoherently.

\subsection{S4: Maximum-entropy adversary of order $k$}
S4 samples from an exponential family that starts from the uniform distribution and adds constraints that can be
computed exactly,
\begin{equation}
  P_{\mathrm{S4}}(x)\propto e^{u(x)},\quad
  u(x)=\sum_{w=1}^m c_wf_w(x)+\!\!\sum_{\substack{A\subseteq[n]\\1\le|A|\le k}}\!\!J_As_A .
  \label{eq:adv-s4}
\end{equation}
The collective part is fitted to the averages of all tested weights, $\mathbb E[f_w]=\bar c_w$ for $w\le m$, and the
couplings to every individual correlator up to weight $k$, $\mathbb E[s_A]=\langle Z_A\rangle$ for $|A|\le k$ (for
$w\le k$ the collective constraints follow from the individual ones; we remove this redundancy by taking the $J_A$ of
each weight with zero mean). Among all distributions satisfying these constraints, $P_{\mathrm{S4}}$ has maximal entropy.
By default $k=2$, i.e., fields $J_{\{j\}}$ and pairwise couplings $J_{\{j,l\}}$ (an Ising model); the correlators of
weight $w>k$ on individual subsets are then fixed only by the maximum-entropy extrapolation. A larger $k$ reproduces
more of the instance, but the number of couplings grows as $n^k$; for $k=m$, S4 reproduces every tested correlator.
The parameters are learned by stochastic approximation on persistent Markov chains, and samples are generated by
Markov chain Monte Carlo with Glauber dynamics.

\subsection{S5: Exponentially tilted symmetric adversary}
S5 combines S3 and S4. It takes $P_{\mathrm{S3}}$ as the reference and multiplies it by an exponential weight,
\begin{equation}
  P_{\mathrm{S5}}(x)\propto P_{\mathrm{S3}}(x)\,e^{u(x)},
  \label{eq:adv-s5}
\end{equation}
with $u$ as in~\eqref{eq:adv-s4} for $k=2$, fitted to the same constraints as S4. Among all distributions satisfying
these constraints, $P_{\mathrm{S5}}$ is the closest to $P_{\mathrm{S3}}$ in relative entropy, $D_{\mathrm{KL}}(P\,\|\,P_{\mathrm{S3}})$.
Since $P_{\mathrm{S3}}(x)$ cannot be evaluated for a given $x$, S5 works with S3 samples weighted by $e^{u(x)}$: the
parameters are fitted with self-normalized importance weights, and the output is drawn from batches of $B$ S3 samples by
sampling--importance--resampling. The output distribution approaches $P_{\mathrm{S5}}$ as $B\to\infty$; since the
weights are heavy-tailed, some output strings repeat within a batch.

\subsection{S6: Dichotomised-Gaussian adversary}
S6 draws a Gaussian vector $g\sim\mathcal N(0,\Sigma)$ in $\mathbb R^n$, with unit diagonal of $\Sigma$, and outputs
$x_j=\mathbb I[g_j>a_j]$. The thresholds $a_j=\Phi^{-1}\big(\tfrac12(1+\langle Z_j\rangle)\big)$, where $\Phi$ is the
standard normal distribution function, give $\Pr[x_j=1]=\tfrac12(1-\langle Z_j\rangle)$, and every $\Sigma_{jl}$ is the
unique root of
\begin{equation}
  \Pr_{\Sigma_{jl}}[g_j>a_j,\,g_l>a_l]=\tfrac14\big(1-\langle Z_j\rangle-\langle Z_l\rangle+\langle Z_jZ_l\rangle\big)
  \label{eq:adv-s6}
\end{equation}
(if $\Sigma$ is not positive definite, its spectrum is clipped). Like S4 with $k=2$, S6 reproduces all correlators of
weight $w\le2$ exactly, but its higher-weight correlators follow from the Gaussian latent structure (a Gaussian copula)
rather than from the maximum-entropy principle.

\subsection{S7: Correlator-matched autoregressive adversary}
S7 is a generative model trained on the correlators that a polynomial-time prover can compute exactly. It is a fully
visible sigmoid belief network over a fixed random ordering $\pi$ of the qubits, with a collective term,
\begin{equation}
  \Pr\big[x_{\pi(t)}=1\mid x_{\pi(<t)}\big]=\sigma\Big(b_t+\sum_{i<t}W_{ti}s_{\pi(i)}+U_t[h_t]\Big),
  \label{eq:adv-s7}
\end{equation}
where $\sigma$ is the logistic function and $U_t[\cdot]$ is a table indexed by the Hamming weight of the prefix,
$h_t=\sum_{i<t}x_{\pi(i)}$. The
pairwise term represents the individual structure of weights 1 and 2, as in S4, while the table represents
permutation-symmetric structure, including the even/odd parity asymmetry. The parameters minimize
$\sum_S\omega_S(\hat c_S-\langle Z_S\rangle)^2$ over all subsets of weight 1 and 2 and $K'=500$ random subsets of each
weight $3,\dots,m$, where $\hat c_S$ is the model correlator estimated on a batch of samples and
$\omega_S\propto1/(1-\langle Z_S\rangle^2)$, normalized so that every weight has the same total weight. Training starts
from a fit to samples of S6, and samples are drawn exactly, qubit by qubit.

\subsection{S8: Chow--Liu tree adversary}
S8 approximates the output distribution by a tree-structured model. The exact correlators of weight 1 and 2 give all
pair marginals $P_{ij}(a,b)=\Pr[x_i=a,x_j=b]$,
\begin{equation}
  \begin{aligned}
    P_{ij}(a,b)=\tfrac14\big[&1+(-1)^a\langle Z_i\rangle+(-1)^b\langle Z_j\rangle\\
    &+(-1)^{a+b}\langle Z_iZ_j\rangle\big],
  \end{aligned}
  \label{eq:adv-s8-pair}
\end{equation}
and hence the mutual information of every pair of output bits,
\begin{equation}
  I(i,j)=\sum_{a,b\in\{0,1\}}P_{ij}(a,b)\log_2\frac{P_{ij}(a,b)}{P_i(a)\,P_j(b)},
  \label{eq:adv-s8-mi}
\end{equation}
where $P_i(a)=\Pr[x_i=a]$.
S8 takes the maximum spanning tree $\mathcal T$ of the complete graph on the qubits with edge weights $I(i,j)$, roots it
at a qubit $r$, and samples
\begin{equation}
  P_{\mathrm{tree}}(x)=P(x_r)\prod_{u\neq r}P\big(x_u\mid x_{\mathrm{pa}(u)}\big),
  \label{eq:adv-s8-tree}
\end{equation}
where $\mathrm{pa}(u)$ is the parent of $u$ in $\mathcal T$ and the conditional probabilities follow
from~\eqref{eq:adv-s8-pair}. By the Chow--Liu theorem, this is the tree-structured distribution closest to the ideal one
in relative entropy. It reproduces all $\langle Z_j\rangle$ and the $n-1$ pair correlators on the edges of $\mathcal T$;
all other correlators are fixed by the tree.

\subsection{S9: Low-rank latent-factor adversary}
S9 thresholds a Gaussian vector as S6, but restricts its correlations to rank $d\ll n$:
\begin{equation}
  s_j^*=\mu_j+\sum_{t=1}^d\Lambda_{jt}z_t+e_j,\qquad x_j=\mathbb I[s_j^*<0],
  \label{eq:adv-s9}
\end{equation}
with $z\sim\mathcal N(0,I_d)$ and independent $e_j\sim\mathcal N(0,\psi_j)$. The loadings come from the $d$ largest
eigenvalues $\lambda_t$ and eigenvectors $v_t$ of the latent correlation matrix $\Sigma$ of S6,
$\Lambda_{jt}=(v_t)_j\sqrt{\lambda_t}$, the noise fills the diagonal, $\psi_j=\max\big(1-\sum_t\Lambda_{jt}^2,\epsilon\big)$,
and $\mu_j=\Phi^{-1}\big(\tfrac12(1+\langle Z_j\rangle)\big)\big(\sum_t\Lambda_{jt}^2+\psi_j\big)^{1/2}$ reproduces every
$\langle Z_j\rangle$ exactly. The pair correlators are reproduced up to the rank-$d$ truncation of $\Sigma$ (for $d=n$,
S9 reduces to S6); we use $d=\lceil\sqrt n\,\rceil$.

\section{Proof of Theorem~\ref{thm:zs}}\label{app}
\begin{proof}
For $s\in\{\pm1\}^S$ let $X_{s,0}=\sum_{j\in S}\theta_j s_j$ and $X_{s,k}=\sum_{j\in S}\theta_{jk} s_j$
for $k\notin S$, so that Eq.~\eqref{eq:iqp-parity-degree2} reads $\langle Z_S\rangle=\mathbb E_s\prod_{g}\cos X_{s,g}$, with
the product over $g\in\{0\}\cup([n]\setminus S)$ and $\mathbb E_s$ - the uniform average over $s$. Observe that $X_{s,g}$ and $X_{s,g'}$ are independent for $g \neq g'$ and for all $s,g$ we have $X_{s,g}\sim\mathcal N(\alpha M_s/\sqrt n,\,w\beta^2/n)$, where $M_s= \sum_{j\in S} s_j$. Throughout, for normally distributed $X$ we use the characteristic function $\mathbb E\,e^{iX}=e^{i \mathbb E X - \mathrm{Var}(X)/2}$, whose real part gives
$\mathbb E\cos X=\cos(\mathbb E X)\,e^{-\mathrm{Var}(X)/2}$. Let $f(s):=e^{-w\beta^2/(2n)}\cos(\alpha M_s/\sqrt n)$. Therefore, we obtain
\begin{equation}
    \mathbb E_{\boldsymbol\theta}\langle Z_S\rangle=\mathbb E_s f(s)^{n-w+1}=e^{-w\beta^2 (n-w+1)/(2n)} \mathbb E_s \cos^{n-w+1}(\alpha M_s/\sqrt n).
\end{equation}
Since $|M_s|\le w = O(\log_2(n))$, we have with $n \to \infty$, that $\cos^{n-w+1}(\alpha M_s/\sqrt n) \to e^{-\alpha^2 M_s^2/2}$. The central binomial bounds along with Stirling approximation gives for values of $M_s$ that $\mathbb E_s\big[e^{-\alpha^2M_s^2/2}\big]=\Theta(1/\sqrt w)$, where the upper bound follows from the finite value of the integral $\int e^{-x^2}$.

Now, $\mathbb E_{\boldsymbol\theta}\langle Z_S\rangle^2 = \mathbb E_{s,s'}\Big[
  \big(\mathbb E_{\boldsymbol\theta}[\cos X_{s,g}\cos X_{s',g}]\big)^{n-w+1}\Big]$, for any fixed $g$.
With $q=\sum_{j\in S}s_js'_j$ we have
$X_{s,g}\pm X_{s',g}\sim\mathcal N\big(\alpha(M_s\pm M_{s'})/\sqrt n,\,2\beta^2(w\pm q)/n\big)$.
Using $\cos X\cos Y=\frac12[\cos(X+Y)+\cos(X-Y)]$ and the characteristic function again
\begin{equation}
  \mathbb E_{\boldsymbol\theta}[\cos X_{s,g}\cos X_{s',g}]
  =f(s)f(s')+e^{-w\beta^2/n}\Big[\cos\tfrac{\alpha M_s}{\sqrt n}\cos\tfrac{\alpha M_{s'}}{\sqrt n}
  \big(\cosh\tfrac{\beta^2q}{n}-1\big)
  +\sin\tfrac{\alpha M_s}{\sqrt n}\sin\tfrac{\alpha M_{s'}}{\sqrt n}\sinh\tfrac{\beta^2q}{n}\Big].
\end{equation}
Since $|q|,|M_s|,|M_{s'}|\le w=O(\log_2( n))$, expanding to leading order gives
$f(s)f(s')\big[1+\varepsilon(s,s')/n^2+o(n^{-2})\big]$ with
$\varepsilon(s,s')=\alpha^2\beta^2qM_sM_{s'}+\frac{\beta^4}{2}q^2$. We raise this to the power
$n-w+1$ and subtract
$(\mathbb E_{\boldsymbol\theta}\langle Z_S\rangle)^2=\mathbb E_{s,s'}\big[f(s)^{n-w+1}f(s')^{n-w+1}\big]$.
Using $f(s)^{n-w+1}=(1+o(1))\,e^{-w\beta^2/2}e^{-\alpha^2M_s^2/2}$, we get
\begin{equation}
  n\,\mathrm{Var}_{\boldsymbol\theta}\langle Z_S\rangle
  =(1+o(1))\,e^{-w\beta^2}\Big(\mathbb E_s\big[e^{-\alpha^2M_s^2/2}\big]\Big)^2\,
  \mathbb E_{\pi\otimes\pi}[\varepsilon],
\end{equation}
where $s,s'$ are independent with law $\pi(s)\propto e^{-\alpha^2M_s^2/2}$. The middle factor is
$\Theta(1/w)$, so it remains to show that $\mathbb E_{\pi\otimes\pi}[\varepsilon]=\Theta(w)$. By independence of $s$ and $s'$,
\begin{equation}
  \mathbb E_{\pi\otimes\pi}[\varepsilon]
  =\alpha^2\beta^2\sum_{j}\big(\mathbb E_\pi[s_jM_s]\big)^2
  +\frac{\beta^4}{2}\sum_{j,k}\big(\mathbb E_\pi[s_js_k]\big)^2.
\end{equation}
By the permutation symmetry of $\pi$, $\mathbb E_\pi[s_jM_s]=\mathbb E_\pi[M_s^2]/w$ and, for
$j\neq k$, $\mathbb E_\pi[s_js_k]=(\mathbb E_\pi[M_s^2]-w)/(w(w-1))$. Moreover
$\mathbb E_\pi[M_s^2]=O(1)$, because $x^2e^{-\alpha^2x^2/2}\le\frac{4}{e\alpha^2}e^{-\alpha^2x^2/4}$
and both $\mathbb E_s[e^{-\alpha^2M_s^2/4}]$ and $\mathbb E_s[e^{-\alpha^2M_s^2/2}]$ are
$\Theta(1/\sqrt w)$. Hence the first sum is $O(1/w)$ and the second equals $w+O(1)$, where the
diagonal terms $j=k$ contribute $w$. Therefore
$\mathbb E_{\pi\otimes\pi}[\varepsilon]=\frac{\beta^4}{2}w+O(1)=\Theta(w)$, and
$\mathrm{Var}_{\boldsymbol\theta}\langle Z_S\rangle=\Theta\big(e^{-w\beta^2}/n\big)$.
\end{proof}

\section*{Acknowledgment}
The authors used large language models (Anthropic's Claude Opus~5.5 and
Claude Fable~5.1, Claude Fable~5.2, and Google's Gemini 4~Hydrogen, and Gemini~1.5) to assist in designing the classical
adversaries S1-S9, in preparing the corresponding simulation code and testing details, and in improving the clarity and grammar of the text. 
The authors verified every step of the manuscript and they take full responsibility for the content of this publication.

\section*{Funding}
P. P. is supported by the Ministry of Education, Youth and Sports of the Czech Republic through the e-INFRA CZ (ID:90254).
R. K. is supported by the European Union under the Quantum error correction codes enhanced by reinforcement learning dedicated for the Ising model-based optimization, contract nr. 01906/2025/RRC via the Operational Programme Just Transition and Moravian-Silesian Region. 

\section*{Author Contributions}
All authors contributed equally to this work.

\section*{Data Availability}
The code that fully covers the findings of this study is openly available on GitHub~\cite{github_rk}.

\bibliographystyle{unsrt}
\bibliography{refs} 

\end{document}